\documentclass[fleqn,usenatbib]{rasti}
\usepackage{mathptmx}
\usepackage[T1]{fontenc}
\usepackage{graphicx}
\usepackage{array}
\usepackage{tikz}
\definecolor{cBlue}{HTML}{0072B2}
\definecolor{cSky}{HTML}{56B4E9}
\definecolor{cGreen}{HTML}{009E73}
\definecolor{cOrange}{HTML}{D55E00}
\definecolor{cYellow}{HTML}{E69F00}
\definecolor{cPurple}{HTML}{CC79A7}
\definecolor{cGrey}{HTML}{5B6670}
\definecolor{cInk}{HTML}{1F2933}
\definecolor{cPaper}{HTML}{F6F8FA}
\usetikzlibrary{arrows.meta,positioning,calc,shapes.geometric,shapes.misc,fit,backgrounds,decorations.pathreplacing,shadows.blur,fadings}
\tikzset{
  every node/.append style={text=cInk},
  card/.style={draw=#1!85!black, line width=0.6pt, rounded corners=2pt, fill=#1!9, align=center, inner sep=3pt},
  cardw/.style={draw=#1!70, line width=0.6pt, rounded corners=2pt, fill=white, align=center, inner sep=3pt},
  tag/.style={font=\scriptsize\bfseries, text=white, fill=#1!85!black, rounded corners=1.5pt, inner sep=2pt},
  flow/.style={-{Stealth[length=2.1mm,width=1.7mm]}, line width=0.8pt, draw=#1},
  flow2/.style={{Stealth[length=2.1mm,width=1.7mm]}-{Stealth[length=2.1mm,width=1.7mm]}, line width=0.8pt, draw=#1},
}
\newcommand{\ico}[4]{\begin{scope}[shift={(#3)},scale=#4]\csname icon#1\endcsname{#2}\end{scope}}

\newcommand{\figsmall}{\fontsize{7}{8.4}\selectfont}

\DeclareRobustCommand{\VAN}[3]{#2}
\let\VANthebibliography\thebibliography
\def\thebibliography{\DeclareRobustCommand{\VAN}[3]{##3}\VANthebibliography}
\title[CAMSPER]{CAMSPER: a governed agentic AI platform for data-intensive science}
\author[A. Molaeinezhad et al.]{
A. Molaeinezhad,$^{1}$\thanks{E-mail: amolaei@ast.cam.ac.uk (corresponding author)}
M. Riello,$^{1}$
N. A. Walton,$^{1}$
R. Daniels,$^{2}$
F. De Angeli,$^{1}$
E. A. Gonz{\'a}lez-Solares,$^{1}$
\newauthor
D. Bressan,$^{3}$
G. D'Ago,$^{1}$
L. Smith,$^{1}$
T. Whitmarsh$^{1}$
and P. Burgess$^{1}$
\\
$^{1}$Institute of Astronomy, University of Cambridge, Madingley Road, Cambridge CB3 0HA, United Kingdom\\
$^{2}$Research Computing Services, University of Cambridge, Roger Needham Building, 7 JJ Thomson Avenue, Cambridge CB3 0RB, United Kingdom\\
$^{3}$Cancer Research UK Cambridge Institute, University of Cambridge, Li Ka Shing Centre, Robinson Way, Cambridge CB2 0RE, United Kingdom
}
\date{}
\journal{CAMSPER introductory preprint\hfill}
\makeatletter
\g@addto@macro\ps@headings{\let\@oddfoot\@empty\let\@evenfoot\@empty}
\g@addto@macro\ps@titlepage{\let\@oddfoot\@empty\let\@evenfoot\@empty}
\makeatother
\hypersetup{pdftitle={CAMSPER: a governed agentic AI platform for data-intensive science},pdfauthor={A. Molaeinezhad et al.},hypertexnames=false}
\begin{document}
\label{firstpage}
\pagerange{\pageref{firstpage}--\pageref{lastpage}}
\maketitle

\begin{abstract}
We present CAMSPER, the Cambridge Scientific Platform for Exploration and Research, a governed agentic AI platform for data-intensive scientific research. It serves both data-oriented scientists and the engineers who build and run the infrastructure of large projects and surveys, with tools for each. CAMSPER agents plan multi-step work, reason over a project's documents, code and data, run scientific tools and computing jobs, and support software development, using models on our own processors, in the Zenith LLM library provided by the Research Computing Services of the University of Cambridge and from commercial providers. Project knowledge is drawn from repositories, documents and team discussions, and models are managed in a Model Studio. Agents work across the projects a user belongs to, and the platform improves through reviewed project memory and lessons. They work within a project-defined governance framework that controls which knowledge, models and tools are available to each user, and records what was done. The platform is reached through web, command-line and embedded interfaces. Originally developed for large astronomical surveys, it is now being deployed by several data-intensive scientific projects, including multidisciplinary work in cancer research. We describe its main capabilities, current research deployments and an evaluation of what project knowledge and tools add to a model.
\end{abstract}


\section{Introduction}\label{sec:intro}

Science increasingly rests on large and varied bodies of data, code and documentation. AI agents, which join a language model to tools and carry a task through several steps, can help research teams to work with them. Survey collaborations are a clear case: they depend on documents, code, tickets, discussions and operational knowledge as well as data. Finding the record behind a technical decision is time-consuming for both new and experienced members. Language-model systems can retrieve and synthesise information from these sources, and coding assistants such as Claude Code and Codex already work well inside a repository \citep{anthropic2026claudecode,openai2026codex}. For a scientific team, however, much of the collaboration's information is unpublished or access-controlled. A project is also more than its science. Its pipelines, databases, services and computing resources have to be run, and oversight of this technical infrastructure and of the computing it consumes is essential to the success of the research.

Important steps have been taken towards this need. For the science itself, ToolUniverse \citep{gao2026toolUniverse} is a very good example: an open platform that gives language models a common way to find, call and combine scientific tools. Its authors report 2,777 tools and more than 130 research skills, spanning machine-learning models, datasets, programming interfaces and scientific packages, and new tools can be generated from plain-language descriptions. Its main focus is biomedical research, in particular drug discovery, genomics and clinical research, where it shows how much agents gain from a rich set of expert workflows. There have also been more focused efforts. AquiLLM \citep{stark2026aquillm} is a RAG-LLM system, joining retrieval-augmented generation (RAG) to a large language model, whose main focus is research materials and project knowledge. It is open source, uses open-weight models and helps research groups capture and search their tacit knowledge. Similar RAG-LLM efforts for research material have been made in astronomy, for example ESOFinder for ESO \citep{sanchezsaez2026esofinder} and a virtual assistant prototype for the Vera C. Rubin Observatory \citep{guy2026rubin}.

CAMSPER is a general agentic AI platform for data-intensive scientific research that also fills the gap between the science of a project and its technical running. It brings these kinds of capability together, with scientific tools and workflows, retrieval over a team's own knowledge and documentation, and joins them to reasoning agents, software development and computing, and to the monitoring of pipelines, services, infrastructure and computing resources, within one project-defined governance framework. It was developed initially for large astronomical surveys, starting with the William Herschel Telescope Enhanced Area Velocity Explorer \citep[WEAVE;][]{jin2024weave} and Gaia \citep{gaia2016mission,gaia2023dr3}. The same design is now being developed for the MOONS survey \citep{cirasuolo2020moons}, 4MOST \citep{dejong2019fourMost}, the Wide-field Spectroscopic Telescope study \citep{mainieri2024wst} and the PLATO mission \citep{rauer2025plato}. We have equipped CAMSPER with a wide set of astronomical tools and codes, such as coordinate, time and cosmology calculators, queries to SIMBAD\footnote{\url{https://simbad.cds.unistra.fr/}}, VizieR\footnote{\url{https://vizier.cds.unistra.fr/}} and Virtual Observatory\footnote{\url{https://www.ivoa.net/}} services, observing planning, isochrone fitting, period searches and the inspection of spectra and FITS files. Its design is modular, so that users and projects can add the codes and packages they need, as skills, tool servers or agents. Beyond astronomy, it is used in spatial omics projects in cancer research, such as SPACE, the Spatial Profiling and Annotation Centre of Excellence,\footnote{\url{https://www.space-cgc.org/}} where tumours are mapped at cellular resolution. CamCEAD is a partner in the SPACE project, and the CAMSPER team in particular has contributed to the design of its data infrastructure and systems.

\begin{figure*}
\centering
\resizebox{0.70\textwidth}{!}{\begin{tikzpicture}[x=1cm,y=1.52cm,flow/.append style={shorten <=1pt,shorten >=1.5pt},font=\fontsize{9.2}{11}\selectfont]
\path[use as bounding box] (0,0) rectangle (17.35,8.55);
\node[anchor=west,font=\figsmall\bfseries,text=cGrey] at (0.18,8.34) {HOW A QUESTION ENTERS};
\node[cardw=cGrey,text width=3.35cm,minimum width=3.72cm,minimum height=0.68cm] (web) at (2.12,7.76) {Web chat};
\node[cardw=cGrey,text width=3.35cm,minimum width=3.72cm,minimum height=0.68cm] (embed) at (6.48,7.76) {Embedded assistant\\(e.g. weaveOR)};
\node[cardw=cGrey,text width=3.35cm,minimum width=3.72cm,minimum height=0.68cm] (cli) at (10.85,7.76) {CAMSPER command line};
\node[cardw=cGrey,text width=3.35cm,minimum width=3.72cm,minimum height=0.68cm] (mcp) at (15.22,7.76) {Claude Code and other clients\\CAMSPER tools via MCP};
\node[card=cBlue,text width=15.95cm,minimum width=16.60cm,minimum height=0.67cm] (scope) at (8.67,6.68)
  {\textbf{Researcher and project context}\quad personal or team project $\mid$ permitted cross-project use $\mid$ access level};
\foreach \n in {web,embed,cli,mcp} {\draw[flow=cGrey] (\n.south) -- (\n.south |- scope.north);}

\node[anchor=west,font=\figsmall\bfseries,text=cGrey] at (0.18,5.98) {EVIDENCE AND ROUTING};
\node[cardw=cYellow,text width=4.77cm,minimum width=5.15cm,minimum height=0.92cm] (sources) at (2.90,5.26)
  {\textbf{Approved project knowledge}\\Git, files, external sources, S3};
\node[card=cYellow,text width=4.77cm,minimum width=5.15cm,minimum height=0.92cm] (rag) at (8.67,5.26)
  {\textbf{Retrieval and source checks}\\depth, citations and access labels};
\node[card=cBlue,text width=4.77cm,minimum width=5.15cm,minimum height=0.92cm] (route) at (14.43,5.26)
  {\textbf{Sovereignty Gateway}\\model, tool and disclosure policy};
\draw[flow=cGrey] (sources.east) -- (rag.west);
\draw[flow=cBlue] (rag.east) -- (route.west);
\draw[flow=cBlue] (scope.south) -- (rag.north);
\draw[flow=cBlue] (scope.south -| route.north) -- (route.north);

\node[cardw=cBlue,text width=15.95cm,minimum width=16.60cm,minimum height=0.28cm,font=\figsmall] (choice) at (8.67,4.46)
  {\textbf{CAMSPER conversation: project-approved model}};
\node[card=cGreen,text width=4.77cm,minimum width=5.15cm,minimum height=0.83cm] (own) at (2.90,3.75)
  {\textbf{CAMSPER local models}\\institution-hosted inference};
\node[card=cGreen,text width=4.77cm,minimum width=5.15cm,minimum height=0.83cm] (zen) at (8.67,3.75)
  {\textbf{Zenith LLM library}\\approved models, Cambridge RCS};
\node[card=cOrange,text width=4.77cm,minimum width=5.15cm,minimum height=0.83cm] (claude) at (14.43,3.75)
  {\textbf{Claude, OpenAI or Gemini}\\project-approved material};
\draw[flow=cBlue] (route.south) -- (choice.north -| route.south);
\foreach \n in {own,zen,claude} {\draw[flow=cBlue] (choice.south -| \n.north) -- (\n.north);}

\node[anchor=west,font=\figsmall\bfseries,text=cGrey] at (0.18,3.08) {SCIENTIFIC WORK};
\node[card=cPurple,text width=15.35cm,minimum width=15.65cm,minimum height=0.85cm] (act) at (8.67,2.27)
  {\textbf{Configurable agents and skills}\quad permitted tools and plugins $\mid$ coding and computation};
\foreach \n in {own,zen,claude} {\draw[flow=cGrey] (\n.south) -- (\n.south |- act.north);}
\draw[flow=cOrange,dashed] (scope.east) -- (17.35,6.68) -- (17.35,2.27) -- (act.east);
\node[cardw=cBlue,text width=15.95cm,minimum width=16.60cm,minimum height=0.68cm] (execution) at (8.67,1.31)
  {\textbf{Task routes}\quad researcher's machine $\mid$ CAMSPER sandbox $\mid$ CAMCEADHUB reviewed jobs};
\draw[flow=cPurple] (act.south) -- (execution.north);
\node[card=cGrey,text width=15.95cm,minimum width=16.60cm,minimum height=0.58cm] (out) at (8.67,0.37)
  {\textbf{Research output}\quad cited answer $\mid$ result $\mid$ plot and code $\mid$ job record};
\draw[flow=cGrey] (execution.south) -- (out.north);
\end{tikzpicture}}
\caption{Reasoning and execution in CAMSPER. A request enters from a supported client with the user's project context. Retrieval follows the active user's governed project access, and the Sovereignty Gateway applies the project's policy to model choice and disclosure. Agents and skills then work with approved tools.}
\label{fig:overview}
\end{figure*}
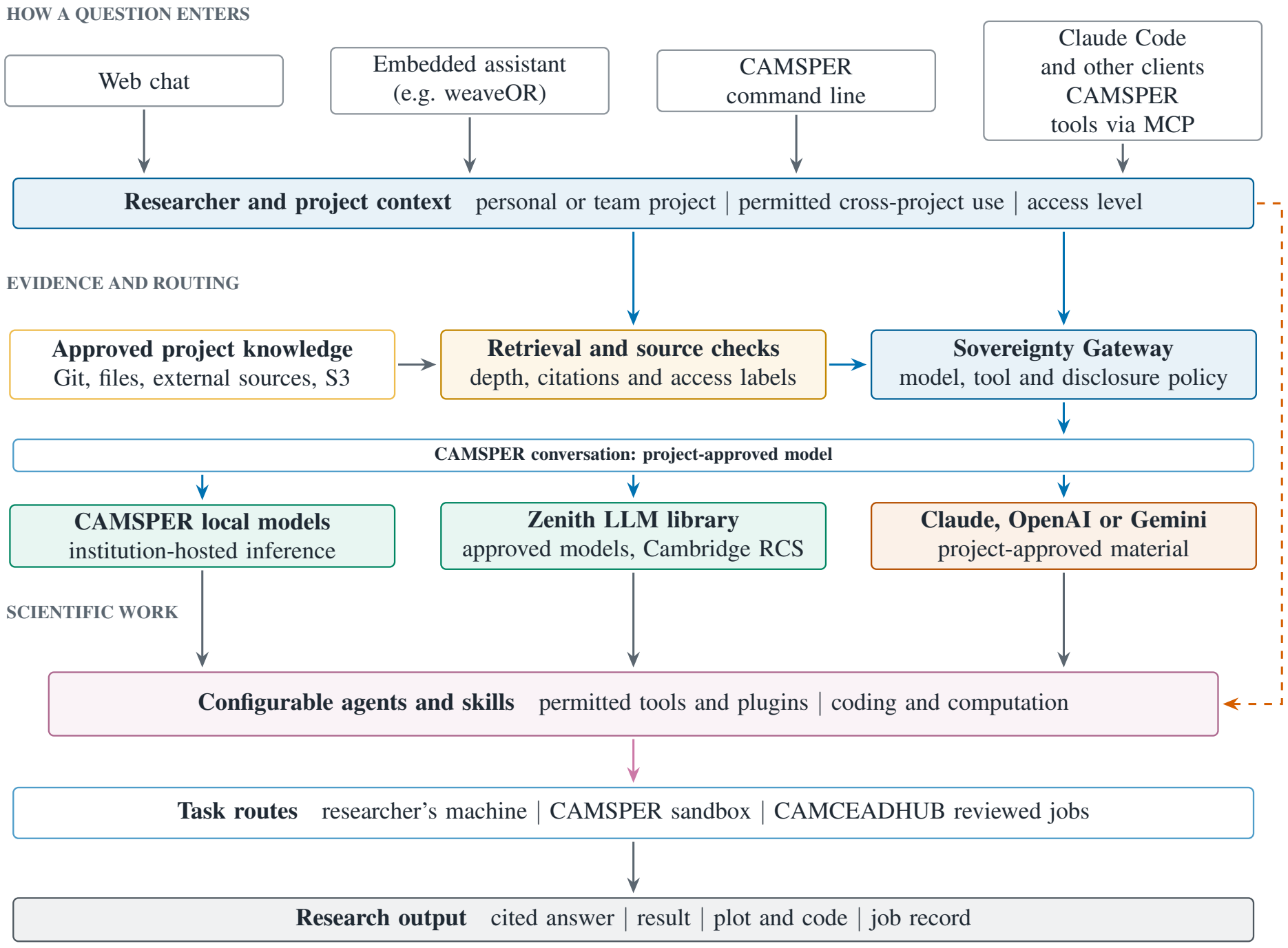

CAMSPER also works across a user's projects and learns from reviewed experience. It serves data-oriented scientists and engineers alike (Section~\ref{sec:roles}). It exposes the same governed capabilities through its chat interface and approved external clients, using the Model Context Protocol \citep[MCP;][]{anthropic2024mcp}. Fig.~\ref{fig:overview} shows the path of a request.

\section{Built for scientists and engineers}
\label{sec:roles}

Data-intensive scientific projects and surveys depend on two closely linked kinds of work. Data-oriented scientists turn the data into results, and engineers build and run the pipelines, databases and computing infrastructure that produce and serve those data. CAMSPER is designed for both. They work in the same project, with the same knowledge and access rules, and each side has tools suited to its work (Table~\ref{tab:roles}). Within the rights of each role, a scientist can trace how a data product was made and an engineer can see how it is used.

\begin{table*}
\caption{CAMSPER for the two sides of a data-intensive scientific projects.}
\label{tab:roles}
\begin{tabular}{>{\raggedright\arraybackslash}p{2.2cm}>{\raggedright\arraybackslash}p{7.0cm}>{\raggedright\arraybackslash}p{7.0cm}}
\hline
 & \textbf{Data-oriented scientists} & \textbf{Engineers and operators} \\
\hline
Find & Cited answers from project documents, meeting threads and the literature. & Cited answers from code, interface documents, tickets and operating procedures. \\
Work & Archive queries, observing plans, spectra and images, statistics and publication figures. & Pipeline operations, Slurm jobs, reruns, retractions and deliveries, with approval. \\
Build & Analysis code, run on their own machine, in a sandbox or on project computing. & Project software, with coding agents that draw on the whole project. \\
Check & Sources behind each result, statistical support and reproducibility records. & Health monitoring, incident triage, database and security checks, code audits. \\
\hline
\end{tabular}
\end{table*}

\section{Projects and governance}

\subsection{Projects and people}

Work in CAMSPER is organised by project. Each project defines its roles, knowledge sources, approved tools and model policy, and this structure is designed for use across disciplines. Members of the University sign in with their University account. External collaborators use accounts protected by two-factor sign-in, which require approval before access is granted. Every document is associated with a project and an access level, so answers reflect the sources available to each user's role.

Registered users can create personal projects and share them with colleagues. CAMSPER includes only the documents and tools approved for the active project role, and keeps project content and permissions separate.

\subsection{The Sovereignty Gateway}

The Sovereignty Gateway is CAMSPER's policy layer. In the chat and programming interface it applies the active user's project and access settings and authorises model access, tool use and external disclosure. Content is sent only to providers that platform and project policy allow. Approved external clients access CAMSPER tools under the user's existing project permissions. Table~\ref{tab:routes} summarises the routes.

\begin{table}
\caption{Where a request can be processed and what governs it.}
\label{tab:routes}
\begin{tabular}{>{\raggedright\arraybackslash}p{2.3cm}p{5.4cm}}
\hline
Route & Governance \\
\hline
Local models & Institution-hosted processing, used for private conversations and local-only projects. \\
Zenith library & Open models provided by University of Cambridge Research Computing Services. Approved models count as local. \\
Claude, OpenAI, Gemini & Subject to user authorisation and outbound policy checks. \\
External clients & CAMSPER tools follow the user's project permissions; local-only material stays within CAMSPER. \\
Public services & Named archives and literature services receive the query they need. \\
\hline
\end{tabular}
\end{table}

Projects may be governed entirely through institution-hosted processing: local-only projects remain within institution-hosted models, agents and approved services. Users may also designate an individual conversation for institution-hosted processing, and conversations that hold restricted project documents remain there. Before the web chat sends a new message to an external model, CAMSPER checks that message, removing credentials and applying additional local checks. Files outside the automatic inspection workflow proceed through explicit user approval. CAMSPER records external disclosures and applies limits to them.

\subsection{Actions and records}

CAMSPER retrieves content automatically within the active user's permissions. In the chat and in agent runs it requires browser confirmation before executing state-changing actions, such as submitting a job, editing a record or sending a message; external clients use their native confirmation flow. Models may propose an action, and authorisation remains with the user.

CAMSPER records requests, tool calls, approvals and model use for audit, manages capacity per user and applies budgets to external models. It operates across partner sites with monitoring, backup and recovery checks. Release checks cover build integrity, security and access control, and audit and provenance records track the origin of stored research assets.

\section{Knowledge and scientific tools}

\subsection{Knowledge sources}

Collaboration-specific work often depends on internal material, and CAMSPER builds each project's knowledge from the places where that material already lives: Git repositories, uploaded files including PDF, office documents and notebooks, web pages, publication lists, Slack channels, Confluence spaces, Jira projects and file areas in object storage. Project administrators register sources for the whole project at the access level they choose, and users can add private sources that only they can read. CAMSPER refreshes registered sources, keeps the origin of every passage and builds a searchable index with a knowledge graph of names and relations. Ingestion checks screen for secrets and for prompt-injection content \citep{greshake2023notWhat}, and documents they identify proceed to operator review.

\subsection{Retrieval and tools}

CAMSPER combines multiple retrieval methods to find relevant project evidence, and can extend retrieval when the initial evidence is insufficient. Answers cite the sources used, identify relevant source conflicts and the source selected, and flag sources that are out of date. In the chat, a background check tests whether cited passages support the answer.

A tool finder selects relevant capabilities from a broad catalogue of approved scientific and operational tools. Reusable skills package approved research workflows for literature, analysis, publication and project operations. Client hooks require confirmation for sensitive commands and apply source routing.

The astronomy part of this catalogue holds more than a hundred read-only tools, about half of them dedicated to Gaia, supporting DR3 and now being extended to DR4. They search the literature in ADS and arXiv, with citations and reference lists; look up objects and catalogues in SIMBAD, NED and VizieR, cross-match them and query Virtual Observatory services; search archives such as SDSS, Pan-STARRS, DESI, MAST and ESO and return image cut-outs and sky charts; support observation planning, from target visibility and the best nights to field-of-view checks; and cover solar-system bodies and exoplanets. For Gaia they query the ESA archive, switching to mirrors when needed, and retrieve source profiles, spectra, light curves and quality and selection-function information. Calculators for coordinates, time, units, cosmology, distances, kinematics, isochrones and period searches run offline, without calling an outside service.

\section{Scientific reasoning and agents}

A scientific question often needs several steps: finding the evidence, choosing a method, running a calculation and checking the outcome. CAMSPER is built for this agentic way of working. A model plans the steps of a request, selects tools, reads their results and revises its approach until it can return a result with supporting evidence.

\subsection{Models}

Several models stand behind CAMSPER, matched to the work. The main local model is Muse Glimmer 1.5 30B \citep{meta2026muse}, an open model from Meta that reasons before it answers. It handles chat and reasoning, reads images, reviews documents, does agent work and scans new documents for planted instructions. A smaller Gemma 4 model \citep{gemmateam2026gemma4} does background work, such as analysing questions, summarising topics and running routine checks, and acts as the second reader of outgoing messages. These models run on processors allocated to us at partner sites. For demanding reasoning and coding, authorised users can select approved models from Anthropic, OpenAI or Google. Open models of the Zenith LLM library, provided by the University of Cambridge Research Computing Services, widen this choice (Section~\ref{sec:zenith}).

\subsection{The Zenith LLM library}
\label{sec:zenith}

The Zenith LLM library, provided by the Research Computing Services (RCS) of the University of Cambridge, is a core part of CAMSPER. It serves open models from several developers, such as Qwen, GLM, Kimi and Mistral, on University hardware, and CAMSPER reaches them through their programming interface, so that requests stay within the University. An approved library model counts as local. It can answer in the chat, including private conversations and local-only projects, run agents and support retrieval, and each project can be given its own list of models for each role. If a library model is unavailable, CAMSPER falls back to its own processors. Projects thus gain large models and a wide choice without sending material to commercial providers.

\subsection{Model Studio}

Model Studio is CAMSPER's workbench for choosing and improving models. For each part of the system, such as answering questions, running agents, reading images, search and re-ranking, it holds candidate models from our own processors, the Zenith library and, for demanding reasoning, commercial providers. It shows which model serves each part, why it was chosen and how it has measured, and it has tools to benchmark candidates against the model in use. It checks for new models in the library and for newer versions of those already known, so that the latest can be compared and brought in. Administrators set which models a project may choose for each role. Changes are recorded and can be undone, and changes to the approved models need the platform owner's consent. A model can therefore be replaced without changing the tools or projects built around it.

\subsection{Agents}

An agent in CAMSPER combines a role, a set of approved tools and a budget for a particular job. Built-in agents include a coding helper, a literature assistant, a pipeline operations assistant, a knowledge curator, a code auditor, a monitoring agent and a helpdesk, and administrators can add further agents for their projects. A dispatching agent can pass parts of a task to specialised agents. Agents run on institution-hosted models by default, with a few built-in ones on Claude. Their tool calls are checked against their permissions and recorded, and changes wait for human approval.

\subsection{Scientific use}

The scientific value comes from joining reasoning to the tools and records of a field. CAMSPER can survey the literature through ADS and arXiv, query archives, plan observations, cross-match catalogues, fit isochrones, search for periods, examine spectra and images, support statistical analysis and prepare publication figures. Results keep a link to the sources and tools behind them, so that they can be checked.

\section{Software development and computation}

Data-intensive scientific research relies on pipelines, databases, services and analysis code that are built and maintained over many years. CAMSPER supports their development at the level of a whole project: repositories, documents, tickets and earlier decisions are part of the context that a coding agent can search, so that it can explain how a pipeline implements a requirement and follow the project's conventions. Developers can use Claude Code with CAMSPER's knowledge, skills and tools, and the \texttt{camsper code} command starts such an agentic coding session on institution-hosted models, or on an approved commercial model. The built-in coding agent writes, runs and fixes code in an isolated sandbox, and further skills audit code against security policy, explain errors and help with testing and version control.

CAMSPER can translate an approved request into a tool call or a computing job, and it offers several places to run code:
\begin{list}{\textbullet}{\setlength{\leftmargin}{1.3em}\setlength{\labelwidth}{0.8em}\setlength{\labelsep}{0.5em}\setlength{\itemindent}{0pt}\setlength{\itemsep}{1pt}\setlength{\topsep}{3pt}\setlength{\parsep}{0pt}}
\item the user's own machine, where the coding session is running;
\item a CAMSPER server, inside an isolated sandbox;
\item CAMCEADHUB, the cloud-based computing platform of CamCEAD, where reviewed jobs run under the researcher's own allocation;
\item Slurm clusters, where CAMSPER helps to write batch scripts, reads the queue, manages jobs for users with the required rights and, through pipelines such as the WEAVE L2 processing, submits and monitors them.
\end{list}
Cloud computing is not tied to a single platform. CAMCEADHUB is the one connected today, and the modular design allows other cloud platforms, such as those based on Amazon Web Services or Microsoft Azure, to be added. Researchers review job inputs, commands and resources before submission. The chat and command-line interfaces can also be embedded in project systems, as in the WEAVE operational repository.

\section{Learning, improvement and cross-project work}

\subsection{Learning from experience}

A research project accumulates experience as well as documents. CAMSPER keeps project memory in four kinds: verified facts, decisions with their reasons and alternatives, temporary context that expires, and each user's private preferences. Members propose facts and decisions, and project verifiers accept them, so that an earlier decision can be recovered with its history. After a piece of work CAMSPER can offer to record what was learned, and the user sees the text before anything is shared. Reviewed lessons can become project knowledge or draft skills, and an answered gap can become a permanent test question. User feedback and regular retrieval examinations guide further improvement, and suggested changes are reviewed by people before they take effect. These learning features are recently introduced.

\subsection{Working across projects}

Research questions often cross project boundaries, for example when a WEAVE analysis needs Gaia astrometry. An authorised user can work with all their projects together: knowledge, tools and agents are drawn from each at the role held there, every source is labelled with its project, and CAMSPER asks which project is meant when a request is ambiguous. Project knowledge and lessons stay with their project, and sharing between projects is a recorded decision. Improvements to the platform itself benefit every project.

\section{Research deployments}

\subsection{WEAVE}

WEAVE is a multi-object and integral-field spectrograph whose data are processed and distributed by a collaboration of many institutes. It is CAMSPER's most complete research deployment: CAMSPER covers the whole WEAVE dataflow, from the ingestion of raw data through L1 and L2 processing to delivery. Team members receive cited answers about the data model, procedures and past decisions. Role-aware workflows search the archive, follow observations through processing, inspect data, diagnose failures and prepare reruns, retractions and deliveries for an authorised operator to approve. Through the WEAVE L2 pipeline, PyAPS \citep{molaeinezhad_pyaps}, CAMSPER organises and automates the processing and manages the high-performance computing through Slurm, while automated monitors flag anomalies for operator review.

\subsection{Gaia}

CAMSPER is currently used by the Cambridge team of Coordination Unit~5 (CU5, photometric and BP/RP processing) and CU9 (catalogue generation and validation) of the Gaia Data Processing and Analysis Consortium (DPAC). It supports Gaia DR3 \citep{gaia2023dr3}, and the team is now extending CAMSPER's tools to support Gaia DR4 \citep{gaia2026dr4}.

\subsection{Spatial omics in cancer research: SPACE}

For SPACE, CAMSPER acts as the knowledge base and as a guide to analysis tools. These include tools used by the SPACE team, among them those developed by the team itself, for example to generate virtual brightfield images of histological stains from multiplexed data \citep{whitmarsh2026brightfield} and to segment nuclei and cells by consensus \citep{irfan2025segmentation}, together with a set of tools widely used in the spatial-omics community \citep{schapiro2022mcmicro,palla2022squidpy,gayoso2022scvi}. CAMSPER supports reviewed method selection, execution preparation and result interpretation, building on the team's earlier data and analysis infrastructure for the imaging of tumours \citep{gonzalezsolares2023imaxt}. This early deployment demonstrates the use of CAMSPER outside astronomy.

\section{Evaluation}

\begin{figure}
\centering
\includegraphics[width=1.0\columnwidth]{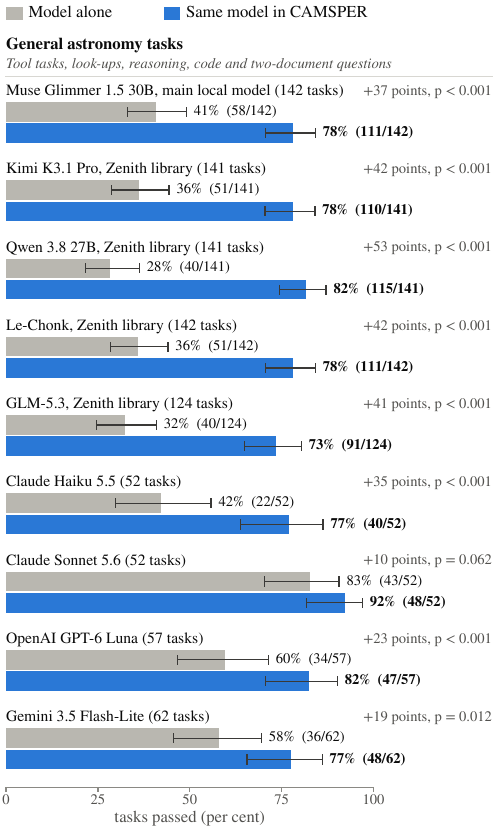}
\caption{What CAMSPER adds to a model (measurements of December 2026). Each pair shows the same questions answered by one model on its own, without tools or retrieval, and by that model in CAMSPER, with tools and retrieved project knowledge. Whiskers are Wilson 95 per cent intervals, and each $p$ value is from an exact McNemar test on the same tasks in both settings. The pairs are separate comparisons, each with its own tasks and access rights.}
\label{fig:bench}
\end{figure}

The purpose of this section is to show what CAMSPER adds to a model, and how large the improvement can be. It does not compare the capabilities of different models, and it does not rate how well a model answers in its original form, without fine-tuning. Each model is compared only with itself: it answers the same questions twice, on its own, without tools or retrieval, and in CAMSPER, with tools served over the Model Context Protocol and project knowledge retrieved for the question. All models are used as released. The 148 public questions comprise 40 astronomy tool tasks, 60 look-up, reasoning, coding and tool questions, and 48 questions that need facts from two public documents. All were written for this study and were not used to develop the system. Each was asked once, and scripts decided every result against prepared answer keys; an answer cut at the output limit counted as failed. The local and library models used project-member accounts, and the Claude, OpenAI and Gemini models a public account with public documents and tools only. A question is counted when it was answered and scored in both settings.

The improvement can be large. With CAMSPER's tools and knowledge, every model passed more questions than on its own (Fig.~\ref{fig:bench}). For eight of the nine models the gain is between 19 and 53 percentage points and is statistically significant ($p\leq0.012$). Our main local model, Muse Glimmer 1.5 30B, rose from 41 to 78 per cent (58 to 111 of 142 questions). The gain is largest where the answer depends on documents or tools that a model does not have. On the two-document questions, Muse Glimmer and the Kimi, Qwen, Le-Chonk and GLM models of the Zenith library rose from none to between 29 and 38 of the 44 to 48 scored, and on the astronomy tool tasks from between 6 and 15 to between 18 and 27 of the 33 to 40 scored. The library did not answer 15 of the 148 questions put to GLM in CAMSPER and 5 of the 148 put to it alone; a smaller local model answered in its place, and those questions are not scored. Muse Glimmer always reasons before answering and ran at medium reasoning effort.

Before CAMSPER sends a new message to a commercial provider, outbound screening can ask the user to confirm it, and the tests never confirm. With CAMSPER this happened for between 78 and 88 of the 148 questions put to the Claude, OpenAI and Gemini models, and for 9 or 10 without, so those comparisons rest on 52 to 62 questions. Claude Sonnet 5.6 already passed 83 per cent of its questions on its own; its rise to 92 per cent (43 to 48 of 52) is below the usual threshold of significance ($p=0.062$). CAMSPER's additional context and tool access also increase model cost per task.

\section{Summary}

CAMSPER is a governed AI platform for scientific research that fills the gap between the science of a project and its technical running. It brings a team's knowledge, tools, models and computing together in one place, under rules set by each project. Its main features are:
\begin{list}{\textbullet}{\setlength{\leftmargin}{1.3em}\setlength{\labelwidth}{0.8em}\setlength{\labelsep}{0.5em}\setlength{\itemindent}{0pt}\setlength{\itemsep}{1pt}\setlength{\topsep}{3pt}\setlength{\parsep}{0pt}}
\item \emph{Governed.} Each project decides who can see which material, which models and tools may be used, and which actions need approval. These rules apply to retrieval, models, tool calls and computing jobs, and actions are recorded.
\item \emph{Open and commercial models.} Users can work with open models run on our own processors or served by the Zenith LLM library, provided by the Research Computing Services of the University of Cambridge, and with commercial models from Anthropic, OpenAI and Google. Project policy sets which models each user may use, and for which material.
\item \emph{Modular and expandable.} Users and projects can add new tools, codes and skills, and further models and computing platforms can be connected. A model can be replaced without changing the tools or projects built around it.
\item \emph{Project-oriented and cross-project.} Knowledge, memory, tools and agents are organised by project. A user who belongs to several projects can work across them, with each source labelled by its project.
\item \emph{Learning and improvement.} CAMSPER can keep reviewed experience, user feedback and expert corrections as project knowledge, skills and test questions, so that later work builds on earlier work.
\item \emph{Science and technical running together.} The same platform supports a project's research, through analysis and software development, and its technical operation, through pipeline operation, job management and the follow-up of incidents. It also gives oversight of the services, infrastructure and computing resources that a research project depends on.
\end{list}

\section{Availability}

CAMSPER is available at \url{https://camsper.ast.cam.ac.uk} and \url{https://camsper.ai}. It is operated by the Cambridge Centre of Excellence for Astronomical Data (CamCEAD; \url{https://camcead.ast.cam.ac.uk}). Access is by registration, and research teams interested in using or embedding CAMSPER may contact the CAMSPER team.

\section*{Data availability}
The public questions, answer keys and scoring scripts are available from the corresponding author on request.

\section*{Acknowledgements}
Development of CAMSPER is supported by CamCEAD and the Cambridge Astronomical Survey Unit at the Institute of Astronomy, University of Cambridge, and by Science and Technology Facilities Council grant ST/T003081/1. We thank the IRIS team, and in particular IRIS-STFC, and the Zenith team and the Research Computing Services of the University of Cambridge for their technical support.

For the Zenith library of language models, this work used the University of Cambridge Research Computing Services (RCS) LLM Service. The authors acknowledge the use of resources provided by the Zenith supercomputer, operated by the University of Cambridge and delivered in partnership with Dell Technologies and AMD. Zenith is funded by UK Research and Innovation (UKRI) under the UK AI Research Resource (AIRR; grant ST/Z000890/1), an initiative of the UK Government's Department for Business, Innovation, Science and Trade (BIST), and the National Compute Resource (NCR; grant UKRI4064) programmes.

AI-assisted tools, including CAMSPER itself, were used to draft and edit text, prepare figures and arrange the layout. The authors reviewed and verified the final manuscript and take responsibility for its content.

\section*{Declaration of interests}
The authors declare no conflicts of interest.

\renewcommand{\bibfont}{\scriptsize\linespread{1.0}\selectfont}\setlength{\bibsep}{0pt}
\bibliographystyle{rasti}
\bibliography{references}

\begin{thebibliography}{25}
\expandafter\ifx\csname natexlab\endcsname\relax\def\natexlab#1{#1}\fi

\bibitem[{Anthropic}(2024)]{anthropic2024mcp}
{Anthropic}, 2024.
\newblock {Introducing the Model Context Protocol}, Anthropic news
  announcement.

\bibitem[{Anthropic}(2026)]{anthropic2026claudecode}
{Anthropic}, 2026.
\newblock {Claude Code: Overview}, Product documentation.

\bibitem[Cirasuolo et~al.(2020)]{cirasuolo2020moons}
Cirasuolo, M. et~al., 2020.
\newblock {MOONS: The New Multi-Object Spectrograph for the VLT}, {\it The
  Messenger\/}, {\bf 180}, 10--17.

\bibitem[de~Jong et~al.(2019)]{dejong2019fourMost}
de~Jong, R.~S. et~al., 2019.
\newblock {4MOST: Project overview and information for the First Call for
  Proposals}, {\it The Messenger\/}, {\bf 175}, 3--11.

\bibitem[{Gaia Collaboration} et~al.(2016){Gaia Collaboration}, Prusti,
  de~Bruijne, et~al.]{gaia2016mission}
{Gaia Collaboration}, Prusti, T., de~Bruijne, J. H.~J., et~al., 2016.
\newblock {The Gaia mission}, {\it Astronomy \& Astrophysics\/}, {\bf 595}, A1.

\bibitem[{Gaia Collaboration} et~al.(2023){Gaia Collaboration}, Vallenari,
  Brown, et~al.]{gaia2023dr3}
{Gaia Collaboration}, Vallenari, A., Brown, A. G.~A., et~al., 2023.
\newblock {Gaia Data Release 3}, {\it Astronomy \& Astrophysics\/}, {\bf 674},
  A1.

\bibitem[{Gaia Collaboration} et~al.(2026){Gaia Collaboration}, Brown,
  Vallenari, et~al.]{gaia2026dr4}
{Gaia Collaboration}, Brown, A. G.~A., Vallenari, A., et~al., 2026.
\newblock {Gaia Data Release 4. Content and properties}, arXiv:2612.06191.

\bibitem[Gao et~al.(2026)Gao, Zhu, Sui, et~al.]{gao2026toolUniverse}
Gao, S., Zhu, R., Sui, P., et~al., 2026.
\newblock {ToolUniverse: an open platform for democratizing AI scientists},
  {\it Nature Methods\/}, doi:10.1038/s41592-026-03412-3.

\bibitem[Gayoso et~al.(2022)Gayoso, Lopez, Xing, et~al.]{gayoso2022scvi}
Gayoso, A., Lopez, R., Xing, G., et~al., 2022.
\newblock {A Python library for probabilistic analysis of single-cell omics
  data}, {\it Nature Biotechnology\/}, {\bf 40}, 163.

\bibitem[{Gemma Team} et~al.(2026){Gemma Team}, El~Abd, Aggarwal,
  et~al.]{gemmateam2026gemma4}
{Gemma Team}, El~Abd, S., Aggarwal, V., et~al., 2026.
\newblock {Gemma 4 technical report}, arXiv:2607.02770.

\bibitem[{González-Solares} et~al.(2023){González-Solares}, {Dariush},
  {González-Fernández}, et~al.]{gonzalezsolares2023imaxt}
{González-Solares}, E.~A., {Dariush}, A., {González-Fernández}, C., et~al.,
  2023.
\newblock Imaging and molecular annotation of xenographs and tumours ({IMAXT}):
  High throughput data and analysis infrastructure, {\it Biological Imaging\/},
  {\bf 3}, e11.

\bibitem[Greshake et~al.(2023)Greshake, Abdelnabi, Mishra, Endres, Holz, \&
  Fritz]{greshake2023notWhat}
Greshake, K., Abdelnabi, S., Mishra, S., Endres, C., Holz, T., \& Fritz, M.,
  2023.
\newblock {Not What You've Signed Up For: Compromising Real-World
  LLM-Integrated Applications with Indirect Prompt Injection}, in {\em
  Proceedings of the 16th ACM Workshop on Artificial Intelligence and Security
  (AISec 2023)\/}, pp. 79--90.

\bibitem[Guy et~al.(2026)Guy, Yablonski, Meisner, Megias~Homar, Fisher-Levine,
  Ali, Hu, \& Stubbs]{guy2026rubin}
Guy, L.~P., Yablonski, C., Meisner, A.~M., Megias~Homar, G., Fisher-Levine, M.,
  Ali, E.~E., Hu, T.~J., \& Stubbs, C.~W., 2026.
\newblock {Development of a Retrieval-Augmented Generation Virtual Assistant
  for Enhanced Information Discovery at Rubin Observatory}, arXiv:2607.01659.

\bibitem[{Irfan} et~al.(2025){Irfan}, {González-Solares}, {Whitmarsh},
  {Molaeinezhad}, {Al Sa’d}, {Mulvey}, {Ribes}, {Fatemi}, {Bressan}, \&
  {Walton}]{irfan2025segmentation}
{Irfan}, M.~O., {González-Solares}, E.~A., {Whitmarsh}, T., {Molaeinezhad},
  A., {Al Sa’d}, M., {Mulvey}, C.~M., {Ribes}, M.~P., {Fatemi}, A.,
  {Bressan}, D., \& {Walton}, N.~A., 2025.
\newblock Robust consensus nuclear and cell segmentation, {\it Frontiers in
  Genetics\/}, {\bf 16}, 1547788.

\bibitem[Jin et~al.(2024)Jin, Trager, Dalton, et~al.]{jin2024weave}
Jin, S., Trager, S.~C., Dalton, G.~B., et~al., 2024.
\newblock {The wide-field, multiplexed, spectroscopic facility WEAVE: Survey
  design, overview, and simulated implementation}, {\it Monthly Notices of the
  Royal Astronomical Society\/}, {\bf 530}(3), 2688--2730.

\bibitem[Mainieri et~al.(2024)Mainieri, Anderson, Brinchmann,
  et~al.]{mainieri2024wst}
Mainieri, V., Anderson, R.~I., Brinchmann, J., et~al., 2024.
\newblock {The Wide-field Spectroscopic Telescope (WST) Science White Paper}.

\bibitem[{Meta}(2026)]{meta2026muse}
{Meta}, 2026.
\newblock {Muse Glimmer 1.5 30B model card},
  \url{https://huggingface.co/meta-models/Muse-Glimmer-1.5-30B}.

\bibitem[Molaeinezhad et~al.(submitted)]{molaeinezhad_pyaps}
Molaeinezhad, A. et~al., submitted.
\newblock {PyAPS: A unified and scalable processing framework for the WEAVE
  spectroscopic survey}, to RASTI.

\bibitem[{OpenAI}(2026)]{openai2026codex}
{OpenAI}, 2026.
\newblock {Code generation: Codex}, Developer documentation.

\bibitem[Palla et~al.(2022)Palla, Spitzer, Klein, et~al.]{palla2022squidpy}
Palla, G., Spitzer, H., Klein, M., et~al., 2022.
\newblock {Squidpy: a scalable framework for spatial omics analysis}, {\it
  Nature Methods\/}, {\bf 19}, 171.

\bibitem[Rauer et~al.(2025)Rauer, Aerts, Cabrera, et~al.]{rauer2025plato}
Rauer, H., Aerts, C., Cabrera, J., et~al., 2025.
\newblock {The PLATO mission}, {\it Experimental Astronomy\/}, {\bf 59}, 26.

\bibitem[S{\'a}nchez-S{\'a}ez et~al.(2026)S{\'a}nchez-S{\'a}ez, Reinero,
  Vioque, Wittkowski, Rejkuba, Romaniello, Barnes, Pritchard, \&
  Marsset]{sanchezsaez2026esofinder}
S{\'a}nchez-S{\'a}ez, P., Reinero, C., Vioque, M., Wittkowski, M., Rejkuba, M.,
  Romaniello, M., Barnes, A., Pritchard, J., \& Marsset, M., 2026.
\newblock {ESOFinder: an LLM-powered tool to help users navigate ESO
  documentation}, arXiv:2606.30029.

\bibitem[Schapiro et~al.(2021)Schapiro, Sokolov, Yapp,
  et~al.]{schapiro2022mcmicro}
Schapiro, D., Sokolov, A., Yapp, C., et~al., 2021.
\newblock {MCMICRO: a scalable, modular image-processing pipeline for
  multiplexed tissue imaging}, {\it Nature Methods\/}, {\bf 19}, 311.

\bibitem[Stark et~al.(2026)Stark, Saikrishnan, Seenivasan, Boscoe, Lizarraga,
  \& Do]{stark2026aquillm}
Stark, J., Saikrishnan, S., Seenivasan, V., Boscoe, B., Lizarraga, A., \& Do,
  T., 2026.
\newblock {AquiLLM: An Architecture for Supporting Tacit Knowledge Capture in
  Research Groups}, arXiv:2608.08883.

\bibitem[{Whitmarsh} et~al.(2026){Whitmarsh}, {Al Sa’d}, {González Solares},
  {Molaeinezhad}, {Irfan}, {Mulvey}, {Paez-Ribes}, {Fatemi}, {Cope}, {Hua},
  {Hannon}, {Bressan}, \& {Walton}]{whitmarsh2026brightfield}
{Whitmarsh}, T., {Al Sa’d}, M., {González Solares}, E., {Molaeinezhad}, A.,
  {Irfan}, M.~O., {Mulvey}, C., {Paez-Ribes}, M., {Fatemi}, A., {Cope}, W.,
  {Hua}, K., {Hannon}, G., {Bressan}, D., \& {Walton}, N., 2026.
\newblock A toolkit for generating virtual brightfield images of histological
  and immunohistochemical stains from multiplexed data with {AI}-based channel
  selection and image enhancement, {\it Frontiers in Bioinformatics\/}, {\bf
  6}, 1765143.

\end{thebibliography}
\label{lastpage}
\end{document}